\documentclass[11pt]{article}
\usepackage[a4paper,margin=25mm]{geometry}
\usepackage[T1]{fontenc}
\usepackage{newtxtext,newtxmath}
\usepackage{amsmath}
\usepackage{bm}
\usepackage{graphicx}
\usepackage{booktabs}
\usepackage{array}
\usepackage{setspace}
\usepackage[american]{babel}
\usepackage[natbibapa]{apacite}
\renewcommand{\doiprefix}{https://doi.org/\ignorespaces}
\usepackage[hidelinks]{hyperref}
\begin{document}
\shortcites{bai2023real,chen1999tool,chou2026autoseg,guttman1984r,helu2018linking,iso14649part10,iso14649part11,jantunen2002summary,kolar2022indirect,li2020deep,li2022systematic,liu2019cpmt,mazurkiewicz2024virtual,newson2009hidden,oyename2026multi,qiu2025step,teti2010advanced,xiao2015complete,xiao2024step,xu2005stepcompliant}

\begin{center}
{\Large\bfseries STEP-NC edge--cloud manufacturing system featuring
real-time workingstep navigation for tool breakage monitoring\par}
\bigskip
Mingkang Zhang$^{a}$, Wenlei Xiao$^{a,b,*}$, Songyuan Xue$^{a}$,
Yan Liu$^{a}$, Chen Yang$^{a}$, Gang Zhao$^{a,b}$\par
\medskip
{\small
$^{a}$School of Mechanical Engineering and Automation, Beihang University,
No.~37 Xueyuan Road, Haidian District, Beijing 100191, China\\
$^{b}$Key Laboratory of Digital and Intelligent Manufacturing Technology
for Aviation Equipment, Ministry of Industry and Information Technology,
Beijing 100191, China\\[3pt]
$^{*}$Corresponding author: Wenlei Xiao, xiaowenlei@buaa.edu.cn,
ORCID 0009-0003-6273-347X\\[3pt]
E-mail addresses: by2507161@buaa.edu.cn (M.~Zhang), xiaowenlei@buaa.edu.cn
(W.~Xiao), xuesongyuansy@buaa.edu.cn (S.~Xue), yan\_liu@buaa.edu.cn
(Y.~Liu), yang\_chen@buaa.edu.cn (C.~Yang), zhaog@buaa.edu.cn (G.~Zhao)\par}
\end{center}

\section*{Abstract}
Machining monitors should interpret signals in the context of the
running process. Commercial numerical controllers, however, do not
report which workingstep of the process plan is running. A monitor that
sees only the signal therefore cannot tell a broken tool from a planned
parameter change. In an edge--cloud manufacturing system, the STEP-NC
process plan is available next to the machine. Each workingstep links a
feature, an operation, a tool, a toolpath and cutting parameters. This
paper uses this knowledge for tool breakage monitoring. The plan is
converted into a toolpath map whose primitives carry their workingstep,
operation and tool. A three-dimensional R-tree retrieves the primitives
near each tool position, and an online hidden Markov model infers the
running workingstep from the position sequence. The operation type of the
workingstep selects the monitored signal, vibration for milling and the
controller spindle load for drilling. The workingstep also supplies a
normal reference and the planned feed and spindle speed. Breakage
detection thus becomes a one-sided test that separates a loss of cutting
from a planned parameter change. On shop-floor recordings, the navigation
agreed with the controller-derived workingstep group on 97.84\% of
frames and with 99.13\% of fine-workingstep anchors. The test raised no
false alarm under more aggressive parameters. It detected all three
drill fractures from the spindle load. From vibration, it detected both
end-mill fractures with a tool-level reference and one with the
workingstep reference. Learned anomaly detectors responded to the loss of
cutting mainly when they received the navigated context.

\section*{Highlights}
\begin{itemize}
\item Running workingstep inferred from tool positions with an R-tree and online hidden Markov model
\item Operation type of the workingstep selects vibration or spindle load as breakage evidence
\item Planned feed and speed fix the expected direction of change, avoiding false alarms
\item Replay detected all drill fractures and, with a tool-level reference, both end-mill fractures
\end{itemize}

\noindent\textbf{Keywords:} ISO 14649; Hidden Markov model; R-tree; Map
matching; Hypothesis testing; Process knowledge

\section{Introduction}
\label{sec:introduction}

Tool breakage is among the most damaging events in machining. It occurs
suddenly, and the controller keeps executing the program afterward. The
remaining toolpath is run with a broken tool, the feature is left
unfinished and the workpiece may be scrapped. In the part studied here,
a broken end mill left one slot shallow and the next slot unmachined,
and a broken drill left a hole missing. Timely recognition of tool
failure is therefore needed to reduce scrap and to allow unattended
machining \citep{teti2010advanced,li2022systematic}.

To recognize breakage, a monitor must know what the machine is doing.
The informative signal depends on the operation. Vibration responds when
an end mill stops cutting \citep{chen1999tool}, and spindle torque or
current is the usual indicator for drilling \citep{jantunen2002summary}.
The expected signal level depends on the planned cutting conditions,
which process engineers often change. A more aggressive plan raises the
vibration, while a broken tool lowers it. A commercial controller
executes post-processed numerical control (NC) code and reports neither
the operation nor the plan. A monitor without the plan therefore
confuses the two cases. In the case studied here, a deviation-based rule
raised 36 false alarms in three runs in which the tool was intact and
only the plan was more aggressive (Section~\ref{subsec:res_breakage}).

The knowledge needed to separate the two cases is written in the process
plan. The Standard for the Exchange of Product model data for Numerical
Control (STEP-NC, ISO 14649) describes the machining process instead of
axis motions \citep{xu2005stepcompliant}. A STEP-NC plan is a
sequence of workingsteps. Each workingstep applies one operation to one
machining feature with one tool, and it holds the toolpath and the
planned feed and spindle speed \citep{iso14649part10}. The operation
type states how the feature is machined, for example by drilling or by
milling \citep{iso14649part11}. STEP-compliant controllers interpret
such plans and therefore know the running workingstep
\citep{xiao2015complete}. \citet{qiu2025step} showed with such a
controller that workingstep knowledge improves online tool wear
monitoring. These controllers, however, require an open or modified
control kernel.

For commercial machines, \citet{xiao2024step} proposed a STEP-NC
edge--cloud manufacturing system that leaves the controller unmodified.
Its cloud side stores the plans and the collected data and dispatches
machining tasks. Its edge side, next to each machine, post-processes the
plan into a controller-specific NC program, acquires signals through
vendor protocols and tags the data by workingstep. This paper builds on
that system. The open question is how the edge side learns at run time
which workingstep is being executed.

Several routes exist. Open Platform Communications Unified Architecture
(OPC UA) and MTConnect expose machine data to
external systems \citep{liu2019cpmt}, and \citet{helu2018linking}
aligned planned NC data with MTConnect observations through dynamic
time warping.
Program progress can be read online, but its meaning differs between
controllers. In the workshop studied here, two controllers report the
physical line of the executing block, while the FANUC and Mitsubishi
controllers report only the ordinal of the current N-labeled segment.
Several controllers offer no data subscription and are polled every
100--200\,ms \citep{xiao2024step}, so short blocks can fall between
two reads. Phase markers can be written into the NC program, but this is
costly and may be impossible for certified programs
\citep{mazurkiewicz2024virtual}. \citet{chou2026autoseg} identify
machining intervals from G-code and sensor signals, and
\citet{mazurkiewicz2024virtual} cluster machine states without labels.
Their intervals and states are not linked to the workingsteps of a
process plan. The point lookup of
\citet{xiao2024step} searches for a coincident instruction point,
while continuously sampled tool positions usually lie between programmed
points.

Locating a position among many toolpath primitives is a spatial query.
The R-tree indexes non-point objects by their bounding boxes
\citep{guttman1984r}. Choosing the correct candidate from a sequence
of noisy positions is the map-matching problem of transportation.
\citet{newson2009hidden} solved it with a hidden Markov model whose
emission reflects geometric proximity and whose transition reflects
route topology. Toolpaths differ from road networks. They are
three-dimensional, their execution order is nearly unidirectional, and
different workingsteps may pass through the same region.

Tool breakage has been detected from cutting force, vibration, acoustic
emission and spindle power or current \citep{li2022systematic}.
Controllers report spindle current without added sensors
\citep{kolar2022indirect}. Breakage events are rare, so learned
detectors have few failure samples. \citet{li2020deep} therefore
trained an anomaly detector on normal machining only. The signal level, however,
also depends on the operation and the cutting parameters.
\citet{bai2023real} addressed time-varying cutting conditions with
parameter-insensitive indicators and the material removal rate. A
threshold or model without process context can still mistake a planned
change of cutting condition for a tool failure.

\begin{figure}[!htbp]
\centering
\includegraphics[width=\textwidth]{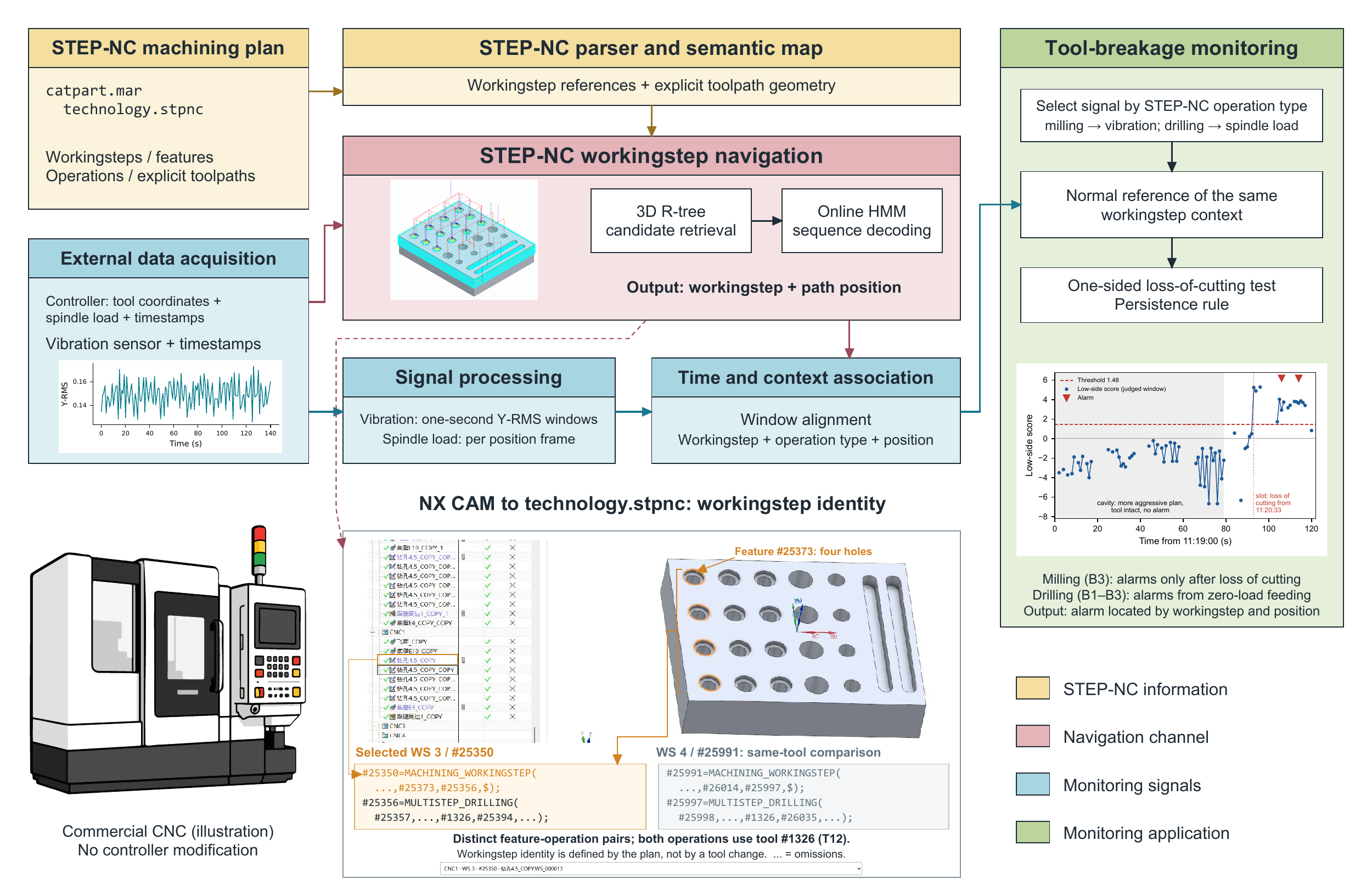}
\caption{Framework for workingstep navigation and context-aware
tool-breakage monitoring in the STEP-NC edge--cloud system of
\citet{xiao2024step}. Tool coordinates are matched to the STEP-NC
toolpath map (red). Vibration and spindle load are the monitoring
signals (blue). The operation type of the workingstep selects the signal
for a one-sided loss-of-cutting test (green). The NX screenshot links one
drilling operation to its STEP-NC entities. The inset shows the test on
run B3.}
\par\smallskip{\raggedright\noindent\footnotesize\textit{Alt text:} Block diagram. On the left, a STEP-NC plan file with
workingstep, operation and toolpath entities and a CAM screenshot. In
the middle, red blocks for R-tree retrieval and hidden Markov decoding of
tool coordinates, and blue blocks for vibration and spindle-load
signals. On the right, green blocks for signal selection by operation
type, normal reference and a one-sided test, with an inset plot of
low-side scores in run B3 that cross the threshold only after the slot
loses cutting.\par}
\label{fig:architecture}
\end{figure}

This paper takes the running workingstep from tool positions and uses
its knowledge for monitoring. A cutting tool excites vibration mainly
while it removes material, and the planned feed and spindle speed set
the chip load per revolution. For the same tool, feature and motion
phase, a larger feed per revolution should not lower the vibration. A
broken tool that no longer cuts lowers it toward the idle level. A drill
fed into the material without spindle torque has stopped cutting.
Figure~\ref{fig:architecture} shows the resulting framework. The
contributions are as follows.
\begin{enumerate}
\item A real-time workingstep navigation method. The STEP-NC plan is
indexed by toolpath geometry with a three-dimensional (3D) R-tree, and
an online hidden Markov model infers the running workingstep from tool
positions alone.
\item A context-aware monitoring method. Breakage detection is posed as
a one-sided hypothesis test. The workingstep decides when the tool
should cut, its operation type selects the monitored signal and its
normal reference, and its planned parameters fix the expected direction
of change.
\item A shop-floor evaluation on an unmodified commercial controller.
Navigation has run online in the edge client and is compared with
command-point lookup and direct program association. Monitoring is
evaluated by causal replay against coarser references and learned
anomaly detectors.
\end{enumerate}

\section{Methods}
\label{sec:methods}

\subsection{Framework overview}
\label{subsec:architecture}

Figure~\ref{fig:architecture} places the method in the edge--cloud
system of \citet{xiao2024step}. The cloud side supplies the STEP-NC
plan with the machining task and stores the recorded data. All modules of
the method are placed on the edge side. The STEP-NC information is
prepared offline. The navigation channel matches each timestamped tool
coordinate to the workingstep map (Sections~\ref{subsec:map}
and~\ref{subsec:navigation}). The monitoring signals are the vibration
of an external sensor and the spindle load from the controller. The
monitoring application joins the two channels by time and workingstep
and raises an alarm on a persistent loss of cutting
(Section~\ref{subsec:breakage}). The controller is not modified and does
not interpret STEP-NC. At run time, navigation reads only timestamped XYZ
coordinates, and the monitor takes the feed and spindle speed from the
plan. The navigation output $\hat w_t$ is the only workingstep interface
of the monitor, so the same monitor can also use direct program
association (Section~\ref{subsec:direct}).

\subsection{Workingstep-tagged STEP-NC toolpath map}
\label{subsec:map}

\textit{Source of the plan.} The plan is generated on the
computer-aided manufacturing (CAM) side of the platform.
\citet[Section~3.2]{xiao2024step} export it from CATIA into a
compressed package. \citet[Section~4.1]{oyename2026multi} name this
package the Manufacturing Archive (MAR) and export it from Siemens NX
with a plugin. A MAR file bundles the part and blank geometry, the
STEP-NC process file and a manifest that names the role of each file.
The NX export was used for the part studied here, and the method reads
the process file \texttt{technology.stpnc}.

\textit{Workingstep identity.} Each \texttt{MACHINING\_\allowbreak WORKINGSTEP}
entity references a machining feature and a machining operation
\citep{iso14649part10}. The operation references its tool,
technology and toolpath list. A parser extracts these entities, so the
navigation labels are the workingstep identifiers of the plan itself.
They are not segments inferred from tool changes or controller N labels.
For example, workingstep \#25350 of plan CNC1 references pattern feature
\#25373 and drilling operation \#25356, which uses tool T12. Five such
drilling workingsteps share T12, so a tool change cannot separate them.

\textit{Correspondence with the executed program.} The controller
executes post-processed NC code, not the plan. An offline manifest
therefore links each workingstep to its CAM operation and to its motion
interval in the NC file. Each link is checked by program order, tool
number, feed, spindle speed and, for drilling, the set of hole sites.
Ambiguous links are rejected, and file hashes qualify all identities.

\textit{Toolpath extraction.} The main workplan is traversed in
execution order. Each \texttt{CUTTER\_\allowbreak LOCATION\_\allowbreak TRAJECTORY} of an
operation is converted into primitives. A \texttt{POLYLINE} yields line
segments, and a \texttt{TRIMMED\_\allowbreak CURVE} on a \texttt{CIRCLE} yields a
circular arc. The programmed feedrate $F_k$ is read from the trajectory
or the technology of the operation. Approach, retract and rapid motions
are flagged as non-cutting. Points are expressed in the workpiece
coordinate system of the setup, which must match that of the controller.
Consecutive linear moves are merged only if they share the workingstep,
rapid flag, trajectory type, feedrate and spindle speed, if their
direction cosine exceeds 0.9995 and if their height difference is below
0.01\,mm. Each primitive thus keeps a single process context, and pecks
in opposite directions remain separate. Drilling operations in the
evaluated export contain explicit trajectories, so the navigator follows
the exported pecks and does not rebuild a canned cycle. Drilling given
only by cycle parameters, five-axis tool orientation and cutter radius
compensation are not modeled.

\subsection{Real-time workingstep navigation}
\label{subsec:navigation}

\subsubsection{Problem formulation}

The main workplan defines an ordered sequence of workingsteps
$W=(w_1,\dots,w_M)$. At each sampling instant $t$, the edge system
receives the tool position $\mathbf{x}_t\in\mathbb{R}^3$ in workpiece
coordinates. The decoder can also use a measured feedrate $v_t$, but
only in an ablation. The toolpaths are converted offline into a sequence
of primitives $\Theta=(p_1,\dots,p_N)$ in execution order. Each primitive
$p_k$ is a line segment or a circular arc with length $\ell_k$,
programmed feedrate $F_k$, a cutting flag and workingstep
$\omega(p_k)\in W$. With the cumulative length
$\Lambda_k=\sum_{m<k}\ell_m$, a point at arc length
$\lambda\in[0,\ell_k]$ along $p_k$ has the coordinate
\begin{equation}
    s(p_k,\lambda)=\Lambda_k+\lambda ,
    \label{eq:arclength}
\end{equation}
which maps the 3D toolpath of the whole plan onto one axis. Navigation
estimates the active primitive $\hat{p}_t$, its projected position
$\hat{\lambda}_t$, the workingstep $\hat{w}_t=\omega(\hat{p}_t)$ and the
progress within it,
\begin{equation}
    \pi_t=\frac{s(\hat{p}_t,\hat{\lambda}_t)-s^{\mathrm{start}}_{\hat{w}_t}}
               {s^{\mathrm{end}}_{\hat{w}_t}-s^{\mathrm{start}}_{\hat{w}_t}},
    \label{eq:progress}
\end{equation}
where $s^{\mathrm{start}}_{w}$ and $s^{\mathrm{end}}_{w}$ are the
coordinates at which workingstep $w$ begins and ends. The estimate uses
only observations up to $t$. The output is the last state of the
highest-scoring partial path on a candidate trellis,
\begin{equation}
    \hat{p}_t=\arg\max_{p\in C_t}\;\max_{q_\tau\in C_\tau,\;\tau<t}
    J_t(q_1,\dots,q_{t-1},p),
    \label{eq:optimization_goal}
\end{equation}
where $C_\tau$ is the candidate set at instant $\tau$ and $J_t$ is the
product of the emission and transition weights defined below. These
weights rank paths and are not calibrated probabilities. A 3D R-tree
keeps the candidate sets small, and an online hidden Markov model
separates primitives that are equally close to $\mathbf{x}_t$.

\subsubsection{Spatial candidate retrieval}

The primitives are indexed by a 3D R-tree \citep{guttman1984r} with
three logical levels. The root covers the whole plan, each node of the
second level covers one workingstep, and each leaf holds the bounding box
of one primitive enlarged by a margin $\epsilon_b$. For an observation
$\mathbf{x}_t$, a query box with half-width $r_s$ descends the tree. The
retrieved primitives are filtered by their projection distance, and the
$\kappa$ closest ones form
\begin{equation}
    C_t=\operatorname{TopK}_{\kappa}
    \{p_k\in\Theta \mid d(\mathbf{x}_t,p_k)\le r_s\}.
    \label{eq:candidates}
\end{equation}
Ties are broken by primitive index. Within $r_s$, the R-tree returns the
same candidates as an exhaustive search, so it accelerates retrieval and
does not change the decoding result.

\subsubsection{Online sequence decoding}
\label{subsec:ohmm}

\begin{figure}[!htbp]
\centering
\includegraphics[width=\textwidth]{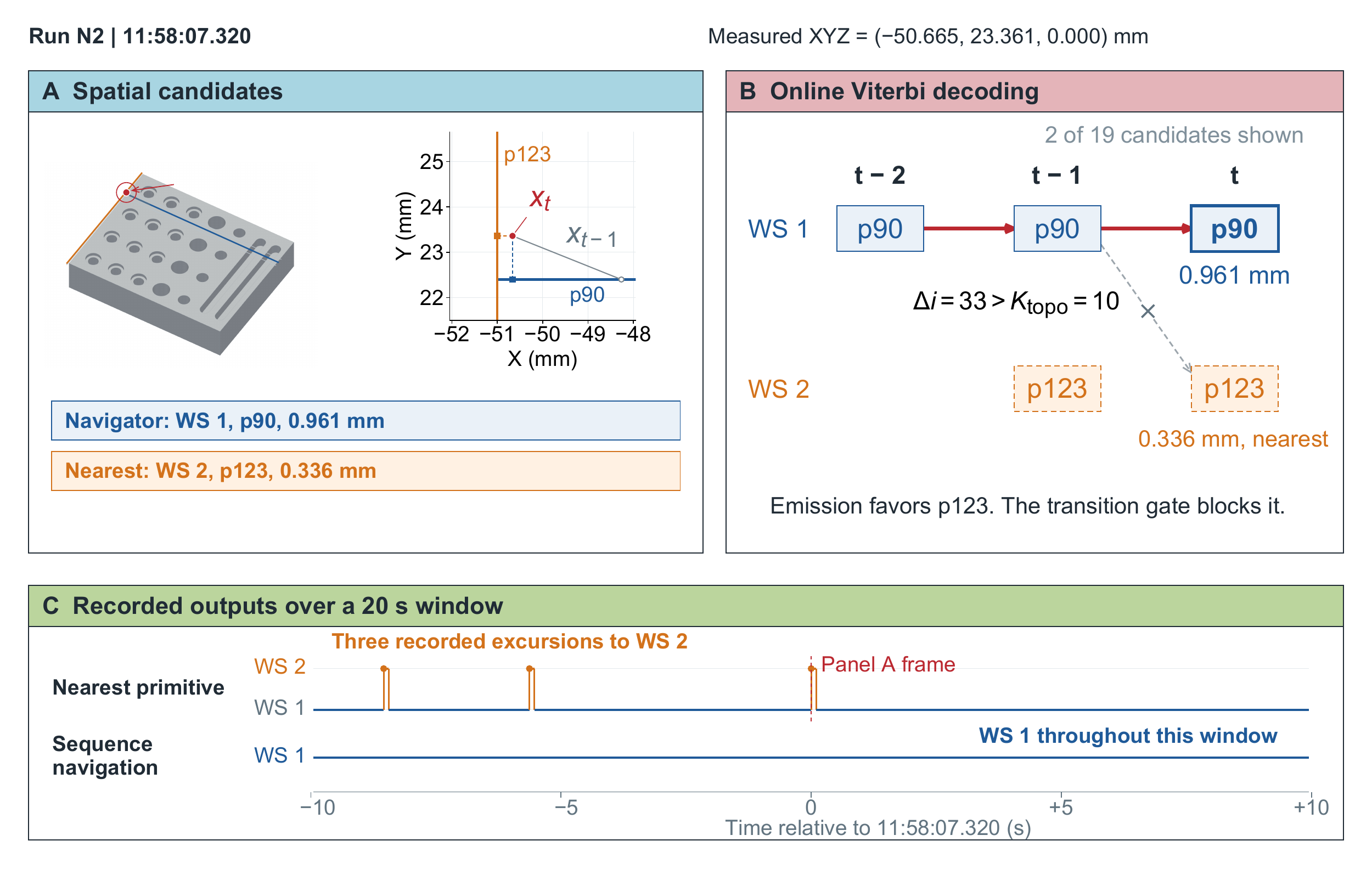}
\caption{A recorded spatial ambiguity in run N2 at 11:58:07.320. (A) The
nearest primitive p123 belongs to workingstep~2 (WS~2), while the
block-text reference is WS~1. (B) The topological gate keeps the decoder on p90 in WS~1.
(C) Over 20\,s, nearest-primitive matching jumps to WS~2 three times,
while sequence navigation stays in WS~1.}
\par\smallskip{\raggedright\noindent\footnotesize\textit{Alt text:} Three panels. Panel A is a local plot in which the measured
tool point lies 0.336\,mm from primitive p123 of workingstep 2 and
0.961\,mm from primitive p90 of workingstep 1. Panel B is a trellis over
three time steps in which the decoded path stays on p90 and the jump to
p123 is blocked because the index difference of 33 exceeds the gate of
10. Panel C is a 20-second timeline in which nearest-primitive matching
jumps to workingstep 2 three times and sequence navigation stays on
workingstep 1.\par}
\label{fig:disambiguation}
\end{figure}

Figure~\ref{fig:disambiguation} shows why the nearest candidate need not
be the correct one. In this frame, the nearest primitive belongs to
workingstep 2, while the block-text reference and the decoder give
workingstep 1.

\textit{Emission.} The emission score is geometric. In the feed-enabled
ablation, it also includes feedrate consistency,
\begin{equation}
    \log\phi_t(p_k)=
    -\frac{d^2(\mathbf{x}_t,p_k)}{2\sigma_{\mathrm{pos}}^2}
    -\mathbb{1}[p_k\ \mathrm{cutting}]\,
     \frac{(v_t-F_k)^2}{2\sigma_{\mathrm{feed}}^2},
    \label{eq:emission}
\end{equation}
where $d(\mathbf{x}_t,p_k)$ is computed by perpendicular projection for a
line segment and on a 0.5\,mm chordal discretization for an arc.

\textit{Transition.} The controller executes the program in order, so
the decoded primitive can only advance, except for small backward steps
caused by noise at primitive boundaries. A transition from $p_i$ at
$t-1$ to $p_j$ at $t$ is allowed only if
\begin{equation}
    -K_{\mathrm{back}}\le j-i\le K_{\mathrm{topo}}.
    \label{eq:topo_gate}
\end{equation}
For an allowed transition, the displacement along the toolpath is
\begin{equation}
    \Delta s_{ij}=s(p_j,\lambda_{j,t})-s(p_i,\lambda_{i,t-1}),
    \label{eq:topo_move}
\end{equation}
which is negative for backward transitions. It is compared with the
Euclidean displacement $\Delta x_t=\|\mathbf{x}_t-\mathbf{x}_{t-1}\|$,
\begin{equation}
    \log\psi_t(p_i,p_j)=
    -\frac{\left(\Delta x_t-|\Delta s_{ij}|\right)^2}{2\sigma_{\mathrm{move}}^2}
    +\mathbb{1}[\Delta s_{ij}<0]\,\log\beta ,
    \label{eq:transition}
\end{equation}
where $\beta<1$ penalizes backward transitions.

\textit{Decoding.} For each observation, the accumulated score of every
candidate is updated with the Viterbi recursion
\begin{equation}
    \delta_t(p_j)=\max_{p_i\in C_{t-1}}
    \left[\delta_{t-1}(p_i)+\log\psi_t(p_i,p_j)\right]
    +\log\phi_t(p_j),
    \label{eq:viterbi_update}
\end{equation}
over the transitions allowed by Eq.~\eqref{eq:topo_gate}. The cost per
observation is $O(\kappa^2)$ after retrieval. The decoder outputs
$\hat{p}_t=\arg\max_{p}\delta_t(p)$ with $\hat{w}_t$ and $\pi_t$. Only
$\delta_{t-1}$ is kept, so memory does not grow with machining time, and
the decision at $t$ is not revised. If no candidate of $C_t$ can be
reached, the decoder is re-seeded with the emission scores of $C_t$. If
$C_t$ is empty, for example during a tool change, the frame is marked as
off the toolpath and the last workingstep is kept. The decoder also
reports
\begin{equation}
    \eta_t=\frac{\exp\delta_t(\hat{p}_t)}{\sum_{p\in C_t}\exp\delta_t(p)} .
    \label{eq:confidence}
\end{equation}
Because $\delta_t$ scores the best path and not the sum over all paths,
$\eta_t$ is a heuristic score and not a posterior probability. It marks
ambiguous frames.

The settings are $r_s=5$\,mm, $\kappa=24$, $\epsilon_b=0.05$\,mm,
$\sigma_{\mathrm{pos}}=0.05$\,mm, $\sigma_{\mathrm{move}}=0.5$\,mm,
$K_{\mathrm{back}}=2$, $K_{\mathrm{topo}}=10$ and $\beta=\exp(-8)$. The
feed-enabled ablation uses $\sigma_{\mathrm{feed}}=300$\,mm/min. They were
fixed before the evaluation and are the same for all runs.

\subsubsection{Direct program association}
\label{subsec:direct}

The workingstep can also come from the program progress. Direct
association needs a fine executing-block index, a controller-specific
reading of it, the executed program version, a block-to-workingstep map
and the capture of every short block. Coordinate navigation needs the
tool-position stream and the STEP-NC toolpath. Only the coordinate route
gives the hole, motion phase and position inside the workingstep, which
the monitor needs under either route. In the evaluated runs, the
current-line channel holds only coarse N markers, so the direct
comparator uses the current-block text. Each block is matched against the
retained program under nondecreasing line hypotheses. An event resolves a
workingstep only when all surviving matches belong to it, and the latest
interpretation is held until the next event.

\subsection{Context-aware tool-breakage monitoring}
\label{subsec:breakage}

The monitor works on one-second windows, and in this section $t$
indexes windows. The window workingstep $\hat w_t$ is the on-path
workingstep that holds at least 80\% of its coordinate samples. The
monitor forms the context
\begin{equation}
 c_t=(a_t,u_t,h_t,\zeta_t,\mathbf{x}_t),
 \label{eq:monitor_context}
\end{equation}
where $a_t$ is the operation family of $\hat w_t$, $u_t$ its tool,
$h_t$ the planned hole for drilling, $\zeta_t$ a motion phase derived
from coordinates and $\mathbf{x}_t$ the median position.

\subsubsection{Detection as a context-conditioned hypothesis test}
\label{subsec:breakage_theory}

\begin{figure}[!htbp]
\centering
\includegraphics[width=0.82\textwidth]{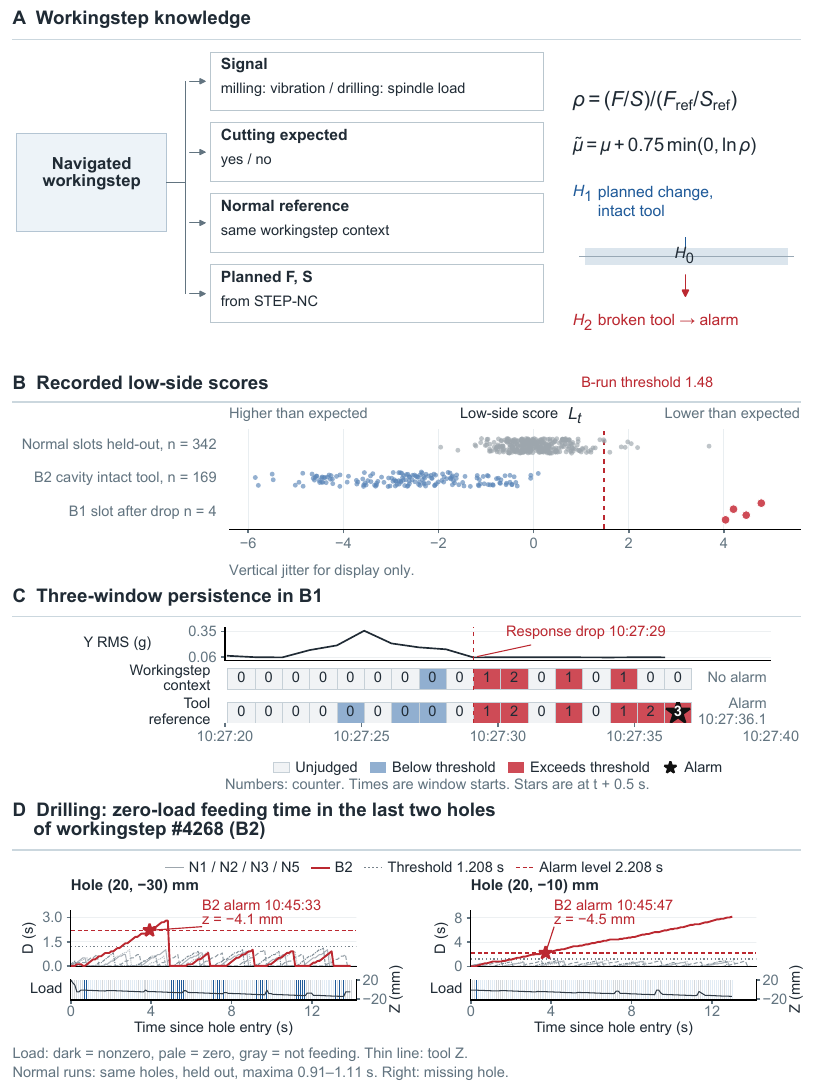}
\caption{Workingstep-context test for tool breakage. (A) Knowledge
retrieved from the navigated workingstep. (B) Low-side scores of milling
windows. A rise in vibration gives a negative score. (C) Evidence
accumulation in B1 after the drop. (D) Zero-load feeding time of the
drill in B2 at the last two holes of workingstep \#4268.}
\par\smallskip{\raggedright\noindent\footnotesize\textit{Alt text:} Four panels. Panel A lists the knowledge retrieved from the
navigated workingstep: the signal chosen by operation type, the expected
cutting state, the normal reference and the planned feed and speed,
with the formula of the expected level. Panel B is a dot plot of
low-side scores in which normal slots and the intact-tool cavity lie
below the threshold of 1.48 and four slot windows of run B1 after the
drop lie above it. Panel C shows window counters for run B1, where the
workingstep-context rule never reaches three consecutive exceedances and
the tool reference alarms at 10:27:36.1. Panel D shows the zero-load
feeding time at the last two holes of a drilling workingstep in run B2,
which rises above the alarm level of 2.208\,s while normal runs stay near
1\,s.\par}
\label{fig:breakage_principle}
\end{figure}

The monitor retrieves the knowledge for the window, derives what the
signal should do and tests whether it does so
(Fig.~\ref{fig:breakage_principle}). The retrieved knowledge is
\begin{equation}
 \mathcal{K}(c_t)=\bigl(e_t,\;\boldsymbol{\theta}_t,\;\xi(a_t),\;P_0(\cdot\mid c_t)\bigr),
 \label{eq:retrieved_knowledge}
\end{equation}
where $e_t$ is the expected engagement from the operation and the phase,
$\boldsymbol{\theta}_t=(F_t,S_t)$ holds the planned feed and spindle
speed, $\xi(a_t)$ is the monitored signal and $P_0(\cdot\mid c_t)$ is the
distribution of that signal in normal windows of the same context. The
signal follows established practice. Milling uses vibration
\citep{chen1999tool}, and drilling uses the spindle load
\citep{jantunen2002summary}, which the controller reports without an
added sensor \citep{kolar2022indirect}. It is read from the type of
the operation entity. In the plans studied here, drilling workingsteps
reference \texttt{MULTISTEP\_\allowbreak DRILLING} operations of ISO 14649-11
\citep{iso14649part11}, and milling workingsteps reference
\texttt{FREEFORM\_\allowbreak OPERATION}. No manual setting per machine and operation
is needed. A window is unjudged if $\hat w_t$ is unknown, if $e_t$ is not
cutting or if $P_0$ has too little support.

For a milling window that should be cutting, the evidence is the
logarithm of the root-mean-square (RMS) vibration,
$\mathbf{y}_t=\ln\mathbf{f}_t$. Let
$\boldsymbol\mu_t$ be the center of $P_0(\cdot\mid c_t)$, and let
$\rho_t=(F_t/S_t)/(F_{\mathrm{ref}}/S_{\mathrm{ref}})$ be the ratio of
planned feed per revolution. Three explanations are considered.
$H_0$, normal cutting: $\mathbf{y}_t$ follows $P_0$. $H_1$, a planned
parameter change with an intact tool: $\mathbf{y}_t$ follows $P_0$
shifted by $g(\rho_t)$, with $g(1)=0$ and $g$ non-decreasing, because a
larger chip load does not reduce the cutting excitation. $H_2$, loss of
cutting: $\mathbf{y}_t$ falls toward the idle level. $H_1$ and $H_2$
both move the signal away from the reference, so a test of deviation
alone confuses them. They differ in direction. Under $H_0\cup H_1$, the
signal stays above $\boldsymbol\mu_t+\min(0,g(\rho_t))$ within normal
scatter, while $H_2$ predicts a level below it. With a power-law
chip-thickness response, $g(\rho)=\gamma\ln\rho$ for $\rho<1$. For
drilling, a drill fed into the material produces torque under
$H_0\cup H_1$ and none under $H_2$.

Breakage is decided by a one-sided test of $H_0\cup H_1$ against $H_2$.
For milling, the statistic $L_t$ is the standardized shortfall below the
expected level, combined over the three axes by the median. Increases
never raise an alarm. For drilling, the statistic $D_t$ is the time for
which the drill is fed into the planned hole without spindle load. An
alarm is the tuple $(t,\hat w_t,u_t,h_t\text{ or }\mathbf{x}_t,L_t\text{
or }D_t)$, which states the workingstep, tool and position of the
evidence.

\subsubsection{Implementation of the test}
\label{subsec:breakage_impl}

\textit{Context and phase.} A vibration window needs at least five
coordinate samples. In a drilling window, 80\% of the samples must lie
within 1\,mm of the same planned hole and 60\% must move downward faster
than 0.2\,mm/s. In a milling window, 60\% must have a planar speed above
0.2\,mm/s. The median depth must satisfy $z\le-0.5$\,mm. A constant
sensor-to-coordinate time shift is estimated once from the first 180\,s
of a run, and no monitoring window starts before 180\,s. The features are
the RMS values of the three vibration axes.

\textit{Normal reference and expected level.} The contextual reference
set of window $t$ holds the eligible normal windows with the same
operation family, tool and phase, within 1.5\,mm of its median position.
Drilling windows must also share the hole. At least three windows from
two normal runs are required. With $y_{rj}$ the log RMS on axis $j$ in
reference window $r$ and $R_{t,n}$ the reference windows from normal run
$n$,
\begin{align}
 \mu_{tj}&=\operatorname{median}_{n}
       \operatorname{median}_{r\in R_{t,n}}y_{rj},\\
 \hat\sigma_{tj}&=\max\Bigl(0.1,\;1.4826\,\operatorname{median}_{n}
 \operatorname{median}_{r\in R_{t,n}}|y_{rj}-\mu_{tj}|\Bigr).
\end{align}
The reference ratio $F_{\mathrm{ref}}/S_{\mathrm{ref}}$ is the most
frequent planned value among the reference windows. The tool is the
same, so the tooth count cancels. The expected level is
\begin{equation}
 \tilde\mu_{tj}=\mu_{tj}+\gamma\,\min(0,\ln\rho_t),
 \label{eq:direction_prior}
\end{equation}
which lowers the expectation for gentler parameters and never raises it
for more aggressive ones, with $\gamma=0.75$.

\textit{Score and decision.} The low-side score is
\begin{equation}
 \nu_{tj}=\frac{\tilde\mu_{tj}-y_{tj}}{\hat\sigma_{tj}},\qquad
 L_t=\operatorname{median}_{j=1,2,3} \nu_{tj},
 \label{eq:score}
\end{equation}
so at least two axes must drop. For each association route, the
threshold is the 99th percentile of normal scores. For a normal test
run, it is computed from the other three normal runs. For the aggressive
runs, it is computed from all four normal runs, which never include an
aggressive run. An alarm occurs on the third consecutive
above-threshold window with the same context. An unjudged window, a
context change or a non-exceedance resets the counter.

\textit{Drilling.} The spindle load is reported by the controller at
the position rate. Within one hole visit, $D_t$ accumulates the time fed
downward below $z=-0.5$\,mm since the last frame with non-zero load.
Retract and dwell frames pause it, and a loaded frame or a change of hole
resets it. The threshold is the 99th percentile of the per-visit maxima
in normal runs, with the same leave-one-run-out assignment. An alarm
occurs when $D_t$ exceeds the threshold by 1\,s, at most once per hole
visit.

\textit{Coarser references.} The tool reference uses all eligible normal
windows of the same tool, and the global reference uses all eligible
normal windows. The score, expected level, calibration and decision rule
stay the same.

\subsection{Implementation}

The edge client acquires data from each controller through its vendor
protocol. It records the tool position in workpiece coordinates, the
program-progress and current-block channels, and the spindle load, each
with a millisecond timestamp. A separate board records the vibration.
Offline, the toolpath map and its R-tree are built from the MAR file, and
normal runs of the same part provide the references. The navigation
service has run online in the edge client. The results below come from a
Python reference implementation of Section~\ref{subsec:navigation},
replayed causally on the recorded data. Both services use only current
and past data, and program progress is not an input to navigation.

\section{Results and discussion}
\label{sec:results}

\subsection{Experimental setup}
\label{subsec:setup}

The platform of \citet{xiao2024step} connects commercial machining
centers from several vendors in an industrial workshop in Ningbo, China.
None of the controllers was modified. A SYNTEC and a CATO controller
report the physical line of the executing block, and a FANUC and a
Mitsubishi controller report only the ordinal of the current N-labeled
segment, which can span several workingsteps. Every controller supplies
the tool position in workpiece coordinates. The breakage experiments
used a WINTOP MC-500 machining center with a Mitsubishi M70A controller.
A triaxial accelerometer with a nominal sensitivity of 100\,mV/g was
added and sampled at 25.6\,kHz per axis. The machines and the run design
are shown in Online Resource 1 (Fig.~S1).

Four normal runs (N1, N2, N3 and N5) and three aggressive-parameter runs
(B1--B3) provide 68,808 position frames, all recorded on 19 July 2026
with aluminum workpieces. A further normal run (N4) is excluded because
its vibration session is incomplete. The median position sampling
interval is 0.101\,s. The aggressive settings were chosen to induce tool
damage. The normal plan CNC1 contains nine workingsteps and the
aggressive plan CNC2 ten. In both, the first two workingsteps (controller
group N1) and the last two (group N3) use end mill T4, and the drilling
workingsteps in between (group N2) use drill T12 for 20 holes. For the
slot, CNC2 raises the feed from 2,500 to 3,500\,mm/min at 7,000\,rpm. For
the cavity, it keeps 2,000\,mm/min and lowers the spindle speed from
7,000 to 6,000\,rpm. Both changes increase the feed per revolution. All
19 CAM operations link uniquely to the 19 workingsteps and their NC
intervals, and the planned milling trajectories lie within 0.030\,mm of
the executed NC path.

\subsection{Workingstep navigation}
\label{subsec:res_navigation}

The position-only navigator is evaluated on all 68,808 frames against
two references derived from the controller records. The coarse
reference forward-fills valid controller N records to the following
frames. The 20,414 frames before the first valid record are excluded,
which leaves 48,394 frames in groups N2 and N3. The fine reference keeps
the recorded blocks that identify exactly one workingstep, each paired
with the nearest frame within 150\,ms, which gives 5,186 anchors. Both
references use the whole record after the run.

\begin{figure}[!htbp]
\centering
\includegraphics[width=\textwidth]{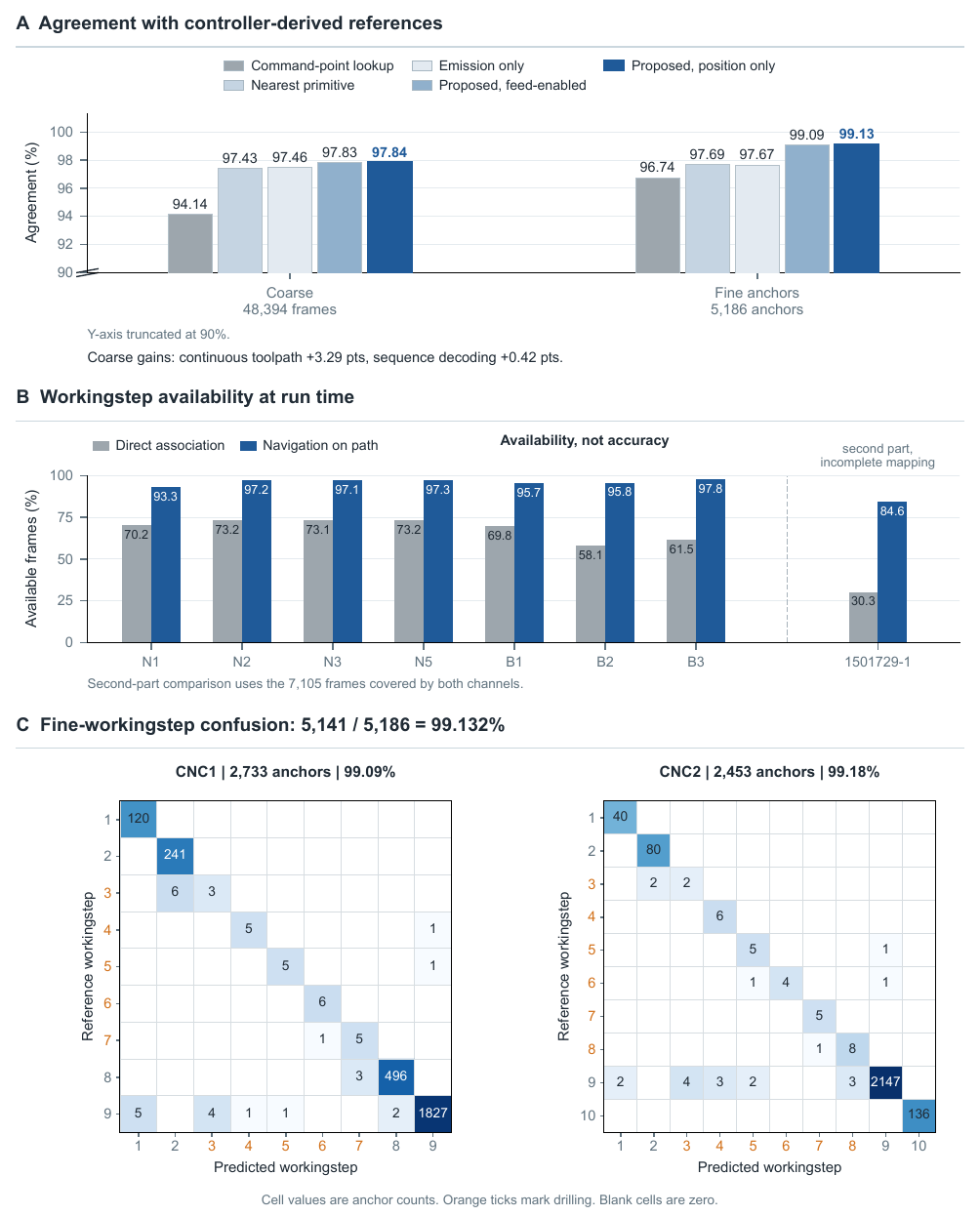}
\caption{Navigation results. (A) Agreement of the five variants with the
coarse reference and the fine anchors. (B) Share of frames with a
workingstep available at run time, per run. (C) Fine-workingstep
confusion of the position-only navigator. Orange tick labels mark
drilling workingsteps.}
\par\smallskip{\raggedright\noindent\footnotesize\textit{Alt text:} Three panels. Panel A is a bar chart of agreement for five
navigation variants, from 94.14\% and 96.74\% for command-point lookup to
97.84\% and 99.13\% for the proposed position-only navigator. Panel B is a
bar chart of the share of frames with a workingstep available per run,
58\% to 73\% for direct block text and at least 93\% for navigation, and
30.3\% against 84.6\% on a second part. Panel C shows two confusion
matrices of reference against predicted workingstep, with most counts on
the diagonal and the errors in short drilling workingsteps.\par}
\label{fig:nav_results}
\end{figure}

Five variants receive the same positions and plan
(Fig.~\ref{fig:nav_results}A). Command-point lookup follows the point
matching of \citet{xiao2024step}, without its G-code assistance, and
takes the workingstep of the nearest programmed point within 5\,mm.
Nearest primitive selects the minimum projection distance. Emission only
ranks candidates without history. The proposed navigator uses position
only, and a further variant adds the feed term. Matching against the
continuous toolpath gives most of the gain. The proposed navigator
exceeds command-point lookup by 3.707 and 2.391 percentage points on
coarse frames and fine anchors, reaching 97.84\% and 99.13\%. Nearest
primitive alone recovers 3.289 and 0.945 points, because sampled
positions usually lie between programmed points. Sequence decoding adds
0.418 and 1.446 points over nearest-primitive matching. The feed term
changes six coarse frames and two anchors in the other direction, so it
is not needed. Across runs, the coarse agreement has a mean of 97.58\%
and a standard deviation of 0.97 points.

The long milling workingsteps dominate the anchors and are almost always
identified (Fig.~\ref{fig:nav_results}C). Most errors lie in the short
drilling workingsteps, where 54 of 69 anchors agree (78.26\%). They
occur mainly at approach events after a tool change, while the output is
still held at the preceding workingstep. The coarse errors form 108
intervals, with a median duration of 0.202\,s and a maximum of 12.858\,s.
The five transitions from group N2 to N3 are recognized 6.530--6.706\,s
after the first controller event, while the tool is off the path in the
tool-change macro and the approach.

The merged CNC1 and CNC2 maps contain 7,353 and 7,154 primitives. At 48
sampled positions, the candidate queries matched exhaustive retrieval.
On an Intel Core i7-11800H with Python 3.12, a navigation call takes a
mean of 0.956\,ms, with a 99th percentile of 3.646\,ms and a maximum of
9.580\,ms. This is far below the sampling interval of 0.101\,s.

\textit{Direct program association.} The archived current-line channel
holds only N markers with values 0--3, not the 2,437 and 2,561 physical
lines of CNC1 and CNC2. The recorded block text misses short blocks.
Every feed block planned to last at least 0.5\,s appears in it, but only
23.7\% of those planned to last less than 0.2\,s do. At run time, the
block text resolves a workingstep on only 58--73\% of the frames, while
navigation stays on the path for at least 93\%
(Fig.~\ref{fig:nav_results}B). On the 48,394 frames with a coarse
reference, ordered block text agrees with the coarse group on 86.93\%,
and navigation agrees on 97.84\% and on 98.88\% of the frames covered by
the text. The reference and the text come from the same controller, so
the direct agreement is a consistency check. A second production part,
1501729-1, has a MAR plan with 32 workingsteps and 8,582 frames but only
323 sampled line and block records and no complete executed program.
Within the 7,105 frames covered by both channels, navigation keeps an
on-path association on 84.55\% of frames, against 30.27\% for a line
dictionary rebuilt from the sampled blocks. On the 163 frames whose block
identifies a single workingstep, navigation agrees on 156 (95.71\%).
With a reliable executing-block map, direct association is the simpler
way to obtain the workingstep. Where that map is coarse or incomplete,
the coordinate route still associates positions with the plan, and in
both cases coordinates supply the position inside the workingstep.

\subsection{Tool breakage}
\label{subsec:res_breakage}

\textit{Ground truth.} The workpieces and tools were inspected after
machining (Online Resource 1, Fig.~S2). The slot end mill is broken in
B1 and B3 and intact in B2. B1 has a second slot of less than one third
of the planned 6\,mm depth. B3 has a shallow first slot and no second
slot. B2 cuts both slots to depth and is therefore a run with changed
parameters and an intact slot tool. The drill is broken in all three B
runs. Each B workpiece lacks hole $(20,-10)$\,mm, and hole
$(20,-30)$\,mm, drilled just before it, does not reach full depth. The
normal workpiece has all 20 holes, and its tools are intact. Together
with the tool path, these measurements bound each fracture time without
any monitored signal (Table~\ref{tab:fracture}).

\begin{table}[!htbp]
\centering\small
\caption{Fracture intervals bounded by the measured workpieces and the
tool path, and the alarms on the direct route.}
\label{tab:fracture}
\setlength{\tabcolsep}{3.5pt}
\begin{tabular}{@{}llllll@{}}
\toprule
Run & Tool & Fracture interval (time) & Signal and reference & Alarm (time) & Delay after interval (s) \\
\midrule
B1 & End mill & 10:27:22.2--10:27:26.0 & Vibration, workingstep & None & -- \\
   &          &                        & Vibration, tool        & 10:27:36.1 & 10.1--13.9 \\
B3 & End mill & 11:20:23.6--11:20:37.9 & Vibration, workingstep & 11:20:46.0 & 8.1--22.4 \\
   &          &                        & Vibration, tool        & 11:20:35.0 & Inside \\
B1 & Drill    & 10:22:13.8--10:22:26.8 & Spindle load & 10:22:17.4, 10:22:31.2 & Inside, 4.4--17.4 \\
B2 & Drill    & 10:45:29.5--10:45:42.5 & Spindle load & 10:45:33.1, 10:45:46.9 & Inside, 4.4--17.4 \\
B3 & Drill    & 11:15:35.7--11:15:48.6 & Spindle load & 11:15:39.3, 11:15:52.5 & Inside, 3.9--16.8 \\
\bottomrule
\end{tabular}
\par\smallskip
{\footnotesize The four normal runs and the intact-tool windows raised
no alarm with any reference on either route. Times are hh:mm:ss.}
\end{table}

\textit{No false alarms under changed parameters.} None of the three
references raises an alarm in any normal run on either route (Online
Resource 1, Table~S1). In the cavity, the B-run X-axis RMS rises from a
normal median of about 0.07\,g to 0.11--0.13\,g. In the slot, the Y-axis
RMS rises from about 0.16\,g to 0.25--0.33\,g before any drop. These
rises agree with the expected direction and raise no alarm. A two-sided
rule on the same contextual reference raised 5, 12 and 19 alarms in the
cavity of B1, B2 and B3.

\textit{Loss of cutting.} In B3, the slot response falls at 11:20:33, at
a commanded depth of $-4.32$\,mm in the first slot. It drops from
0.18--0.33\,g to the idle level of 0.062\,g and stays there for the rest
of the slot program (Online Resource 1, Figs.~S3 and~S4). The first two
windows after the drop score 5.26 and 4.89 against a threshold of 1.48.
The next window is unjudged and resets the counter, so the contextual
rule alarms 13\,s after the drop. In B1, cutting stopped before the tool
first reached $Z=-2$\,mm. The response falls to the idle level at
10:27:29, and all four judged windows after the drop exceed the
threshold (4.03--4.79). They alternate with unjudged windows, so the
contextual rule raises no alarm (Fig.~\ref{fig:breakage_principle}C).
The tool reference alarms in both runs, 7\,s after the B1 drop and 2\,s
after the B3 drop. Its larger pool judges more windows, 227 instead of
152 in B1, and avoids the gaps that interrupt the contextual counter.
The contextual reference separates more strongly, with B3 scores of
1.7--5.3 against 1.48, compared with 1.00--1.23 against 0.84 for the tool
reference. On this part, each slot is cut by one tool, so the tool
reference is close to a workingstep reference. Where one tool performs
dissimilar operations, a tool pool would mix different cutting
conditions. The grouping of the reference is therefore a trade-off
between coverage and separation. The global reference behaves like the
tool reference on the direct route and raises no alarm on the coordinate
route.

\textit{Learned anomaly detectors.} An isolation forest, a one-class
support vector machine and a small autoencoder were trained on normal
windows with library defaults (Online Resource 1, Table~S2). Each used
the three log-RMS features alone or with the navigated context, namely
the planned feed and spindle speed, the operation family and the motion
phase. All used the calibration and persistence rule of the test.
Without context, none detects the drops, because the idle-level response
is unusual only for the workingstep being cut. With context, all
respond to the drops, but their behavior under the changed parameters
depends on the model. The one-class support vector machine flags about
91\% of the intact-tool windows and raises 35--36 false alarms. The
autoencoder raises none on the direct route and 10 on the coordinate
route, and the isolation forest raises none. Their scores are two-sided,
so whether a planned increase is tolerated depends on how each model
extrapolates to unseen parameters. The rule raises no false alarm,
because the plan predicts the direction of change.

\textit{Drilling.} The missing hole $(20,-10)$\,mm is the last planned
hole of workingstep \#4268. With vibration as evidence, 7, 10 and 11 of
the 13 windows at this hole would be judged in B1, B2 and B3, and only
one exceeds the threshold. The hole is drilled in about 14\,s of short
pecks with a 4.5\,mm drill, which gives neither a distinct vibration
response nor three consecutive judged windows. The drilling workingstep
therefore selects the spindle load. In normal runs, the longest zero-load
feeding time is 1.21\,s on the direct route and 1.31\,s on the
coordinate route, the alarm levels are 2.19--2.25\,s and no normal visit
alarms (Online Resource 1, Table~S3). Each B run raises two alarms, at
the last two holes of workingstep \#4268 (Fig.~\ref{fig:breakage_principle}D).
The first lies inside the fracture interval, at most 3.6\,s after the
drill entered the hole in which it broke. The second, at the missing
hole, comes 3.9--4.4\,s after the interval. The coordinate route alarms
at the same holes within 0.5\,s. At the missing hole, only 0--1.2\% of
the fed frames carry load, against 28--46\% in normal holes. Conversely,
the spindle load does not reveal the slot breakage. Its median over
judged slot windows is 1\% in normal runs, 3\% in B runs before the drop
and 0--1\% after it, while the vibration falls from 0.16 to 0.06\,g. Each
operation is therefore monitored through the signal that responds to its
loss of cutting.

\section{Conclusions}
\label{sec:conclusion}

This paper presented a context-aware monitoring method for commercial
numerically controlled machine tools within the STEP-NC edge--cloud system of
\citet{xiao2024step}, with tool breakage as the application. The
method represents the process plan by toolpath geometry, infers the
running workingstep from tool positions and uses the retrieved knowledge
to test what the monitored signal should do.
\begin{enumerate}
\item The navigation agrees with 97.84\% of coarse reference frames and
99.13\% of fine anchors from tool positions alone, against 94.14\% and
96.74\% for command-point lookup. Sequence decoding adds 0.418 and 1.446
points over nearest-primitive matching. Navigation has run online in the
edge client, with a 99th-percentile call time of 3.646\,ms in the
replay. On a part with an incomplete execution-to-plan mapping, it keeps
an on-path association on 84.55\% of frames, against 30.27\% for the
partial line dictionary.
\item The operation type of the workingstep selects vibration for
milling and the spindle load for drilling, and the planned parameters
fix the expected direction of change. The vibration rise caused by the
aggressive parameters raised no alarm, while a two-sided rule flagged it
36 times. A tool-level reference alarmed for both end-mill fractures, at
most 14\,s after the fracture interval. All three drill fractures were
detected at most 3.6\,s after the drill entered the hole. Learned anomaly
detectors did not detect the drops from vibration alone, and with
context their false alarms ranged from none to 36.
\end{enumerate}
Where a reliable executing-block map is available, direct program
association is the simpler way to obtain the workingstep, while
coordinates still supply the position inside it. The evaluation is a
causal replay of seven runs of one program pair on one machine, and the
fracture times are bounded by the workpiece and the tool path, not
measured directly. Future work will test the framework prospectively on
further parts and machines, including parts in which one tool performs
several dissimilar operations, and will extend the map to five-axis
motion.

\section*{Data availability}
The underlying industrial recordings and geometry are not publicly
deposited. The evaluation settings, the static semantic correspondence
and the derived analyses are documented in this article and in Online
Resource 1. Release of the source data requires authorization from the
data owners.

\section*{Author contributions}
M.Z.: conceptualization, methodology, software, validation, formal
analysis, investigation, data curation, visualization, writing (original
draft). W.X.: conceptualization, methodology, resources, supervision,
project administration, writing (review and editing). S.X., Y.L. and
C.Y.: investigation, writing (review and editing). G.Z.: resources,
supervision, writing (review and editing).

\section*{Funding}
None declared.

\section*{Conflicts of interest}
None declared.

\section*{Acknowledgments}
The authors thank Ningbo Beckwell Intelligent Technology Co., Ltd.\ for
providing the industrial validation environment and production data.
During the preparation of this work, the authors used Claude (Anthropic)
and Codex (OpenAI) to improve the language, restructure draft text and
write scripts for data analysis and plotting. The scripts and their
outputs were checked against the recorded data. The authors reviewed and
edited the content and take full responsibility for it.

\clearpage
\bibliographystyle{apacite}
\bibliography{refs}

\end{document}